%% file: main.tex
\documentclass[letterpaper,conference]{IEEEtran}

\usepackage{amsmath,amssymb,amsfonts}
\usepackage{cite}
\usepackage{graphicx}
\usepackage[caption=false,font=footnotesize]{subfig}
\usepackage{url}
\usepackage{xcolor}
\usepackage{booktabs,array}
\usepackage{stfloats}
\usepackage[hidelinks]{hyperref}

\graphicspath{{figures/}}

\begin{document}
\bstctlcite{IEEEcontrol}

\title{Robust Site-Specific Learning for Cellular Positioning Using Digital Twins}
\input{sections/AuthorInfo}

\maketitle
\thispagestyle{empty}

\begin{abstract}
\input{sections/0_Abstract}
\end{abstract}


\section{\MakeUppercase{Introduction}}
\label{sec:introduction}
\input{sections/1_Introduction}

\section{Positioning Framework}
\label{sec:system}
\input{sections/2_System_and_Input}

\section{Learning Robust Positioning Models}
\label{sec:method}
\input{sections/3_MLModels_and_Training}

\section{Numerical Results}
\label{sec:experiments}
\input{sections/4_Experiments_and_Evaluation}

\section{Discussion \& Conclusion}
\label{sec:discussion}
\input{sections/5_Discussion}

\section*{\MakeUppercase{Acknowledgments}}
\input{sections/Acknowledgments}

\bibliographystyle{IEEEtran}
\bibliography{references}

\end{document}

%% file: sections/AuthorInfo.tex
\author{
\IEEEauthorblockN{Canan Cebeci\textsuperscript{1}, Josef Ullrich\textsuperscript{1}, Oveys Delafrooz\textsuperscript{1},
Yiming Li\textsuperscript{2}, Tingjun Chen\textsuperscript{2}, Upamanyu Madhow\textsuperscript{1}}
\IEEEauthorblockA{\textsuperscript{1}Electrical and Computer Engineering, University of California, Santa Barbara\\
\textsuperscript{2}Electrical and Computer Engineering, Duke University\\
\text{\{ccebeci, josef, oveys, madhow\}@ucsb.edu}\qquad \text{\{yiming.li416, tingjun.chen\}@duke.edu}}
}

%% file: sections/0_Abstract.tex
In this paper, we investigate data-driven models for positioning based on uplink RF signatures in wideband MIMO cellular systems, focusing on dense urban environments where standard GNSS-based positioning often incurs large errors due to blockage of satellite line of sight.  Multipath propagation in such settings leads to spatio-temporal signatures which are a function of the position and the propagation environment, but a key difficulty in developing site-specific positioning models that exploit these is the availability of labeled training data.  On the other hand, the increased availability of geographic data and efficient ray tracing tools enables generation of ``unlimited'' amounts of synthetic data. We therefore propose an approach to training site-specific models using digital twins which capture the relatively persistent geometry of the environment via 3D maps, with efficient data augmentation to capture variable aspects of the environment by perturbations to the propagation paths obtained for a given position, obviating the need for repeated ray tracing.  We develop models for collaborative positioning with multiple base stations (BSs) using beam--delay magnitude profiles obtained by processing uplink pilots. Unlike classical time difference of arrival (TDOA) techniques, we do not require tight inter-BS synchronization: each base station uses a local time reference.  For a simulated deployment at 14~GHz (in the emerging FR3 bands), we compare ``early fusion'' (centralized processing) of signatures from multiple BSs with ``late fusion'' of embeddings computed locally at each BS, augmenting across both propagation variations and the number of BSs contributing observations.  We find that models trained with data augmentation are significantly more robust, while providing performance under nominal conditions that is comparable to that of models trained without augmentation.  Our results motivate further investigation of whether positioning models trained with digital twins and heavy augmentation can be deployed in the physical world with little or no site-specific measured training data.

%% file: sections/1_Introduction.tex
We explore data-driven techniques for utilizing radio-frequency (RF) signatures in wideband multiple-input multiple-output (MIMO) systems for positioning services in NextG cellular systems.
Dense urban environments, where positioning using global navigation satellite systems (GNSS) is problematic due to blockage and multipath~\cite{bai2020urbanGNSS,zhang2019gnsserrormap}, are of particular interest. While conventional cellular positioning based on time and angle measurements~\cite{3gpp38305} is also adversely affected by non-line-of-sight (NLOS) propagation~\cite{ericsson2026positioning}, the directions and delays of reflected paths depend on the user location and the geometry of the environment, and hence contain valuable information regarding location. There has been considerable work on exploiting this information using machine learning with complex angle--delay channel representations~\cite{vieira2017fingerprinting}, angle--delay power profiles~\cite{wu2021localize}, and beamformed power--delay profiles~\cite{gante2018beamformed}. Direct AI/ML-based positioning is now supported in 3GPP Release~19~\cite{3gpp38305}.

A key impediment to deploying such techniques over large geographic regions is that the relationship between multipath characteristics and user location is site-specific. Extensive measurement campaigns for training and updating models at each site are difficult to scale. On the other hand, the increasing availability of three-dimensional models of urban environments, from open geographic databases (e.g., OpenStreetMap and Overture Maps~\cite{osm3dbuildings,overturebuildings}) as well as commercial sources, and of computationally efficient open-source ray tracing tools such as Sionna RT~\cite{hoydis2023sionna}, makes it feasible to automate the generation of site-specific training data~\cite{li2024geo2sigmap,morais2024digitaltwin}. While this gives access to ``unlimited'' synthetic data, we must contend with the Sim2Real gap: even a detailed digital twin cannot capture all aspects of propagation, as illustrated by the discrepancies between ray-traced and measured channel characteristics in~\cite{ying2026nyuray}.

The success of domain randomization in robotic perception and control using purely synthetic training data~\cite{tobin2017randomization,peng2018randomization}, and demonstrations of transfer from ray-traced data to measured data for beam prediction~\cite{jiang2023beamprediction}, motivate the following question: Is (nearly) zero-shot transfer of site-specific positioning models from the digital twin to the physical world possible through appropriate data augmentation? Our premise is that much of the information regarding location implicit in multipath propagation is due to relatively persistent features of the environment (e.g., the geometry of buildings). We seek to model these features using a digital twin, while providing robustness to variability in propagation through data augmentation. While physically motivated augmentation has been investigated for positioning using measured channels~\cite{serbetci2025augmentation,schuhmacher2026robust}, ray tracing enables us to perform augmentation at the level of individual propagation paths. In particular, rather than explicitly modeling the objects or material properties responsible for variations in propagation, we abstract their effects on the channel. This allows us to use the same augmentation mechanisms across different deployments and to generate diverse channel realizations without repeated ray tracing.

Our approach is aimed at lowering implementation barriers in cellular positioning. We use beam--delay magnitude profiles obtained by spatial and temporal matched filtering of uplink pilots, avoiding the need to estimate the parameters of individual paths. By referencing delays locally at each base station (BS), we give up information implicit in absolute arrival-time differences, but sidestep the need for tight inter-BS synchronization (see~\cite{gonultas2022fusion} for related work on indoor positioning). We account for variability in the set of BSs providing useful observations during training, and investigate centralized processing of beam--delay profiles (early fusion) and fusion of lower-dimensional features computed at each BS (late fusion).

We describe the positioning framework and augmentation and learning strategies in Sections~\ref{sec:system} and~\ref{sec:method}. Numerical results for a dense urban deployment at 14~GHz and 300~MHz bandwidth with four base stations, each equipped with a 64-element array (Section~\ref{sec:experiments}), illustrate the efficacy of augmented training, particularly when BS observations become unavailable. Section~\ref{sec:discussion} discusses the implications for deployment and issues for further investigation, especially for assessing the feasibility of near zero-shot transfer to the physical world.

%% file: sections/2_System_and_Input.tex
\begin{figure*}[!t]
    \centering
    \includegraphics[width=\textwidth]{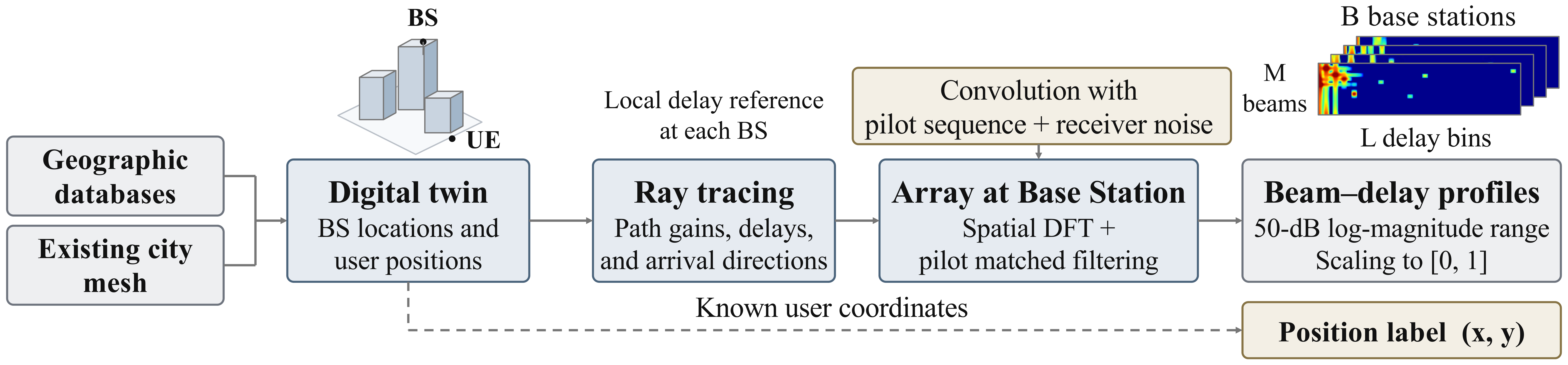}
    \caption{Generation of beam--delay profiles from a digital twin.
    For each sampled user position, the $B$ base stations each produce a $M \times L$ profile from the same uplink pilot.
    The $B$ profiles share the user's coordinates $(x,y)$ as their label.}
    \label{fig:input-pipeline}
\end{figure*}

Given the locations and configurations of the BS arrays and a digital twin of the propagation environment, we generate training data as shown in Fig.~\ref{fig:input-pipeline}. The city model can be constructed from geographic databases (e.g., using Geo2SigMap~\cite{li2024geo2sigmap}) or obtained from an existing database of 3D city models (e.g., BostonTwin~\cite{bostontwin}). We consider $B$ BSs, each equipped with an $M$-element uniform linear array, and sample outdoor user equipment (UE) locations.

Using Sionna RT~\cite{hoydis2023sionna}, we obtain the complex gain, delay, and directions of departure and arrival for each propagation path from the UE to each BS. We trace paths using isotropic antennas at each BS. We then use the orientation of each receive array to identify paths that arrive within its field of view. From the retained paths, we compute the channel impulse response at each antenna element. In order to model local timing acquisition at each BS, we reference the delays to the earliest path at that BS. This is an idealization of the acquisition process at the receiver, but does not use knowledge of the relative arrival times of the signal at the different BSs.

We model the received pilot by convolving the channel impulse response with a Zadoff--Chu sequence $s[n]$ of length $N=839$ (root index $q=29$, cyclic prefix of length 255), and adding receiver noise. On removing the prefix, we take an $M$-point spatial discrete Fourier transform (DFT) across the antenna elements, followed by matched filtering with the pilot sequence. Denoting the received samples in beam $b$ after the spatial DFT by $y_b[n]$, the matched filter output at delay bin $\ell$ is given by
\begin{equation}
Z[b,\ell] = \sum_{n=0}^{N-1} y_b[n]\,s^{*}[(n-\ell)\bmod N].
\label{eq:beam-delay-response}
\end{equation}
We retain $L$ delay bins, and thus obtain an $M\times L$ beam--delay profile at each BS. The angular and temporal resolution of the profiles is governed by the array aperture and signal bandwidth, respectively, and we need not explicitly resolve or associate the multipath components. In order to reduce sensitivity to the prediction of complex path gains by the digital twin, we use only the magnitudes of the matched filter outputs. We express these magnitudes in dB relative to a reference peak, clip them at $-50$~dB, and scale to $[0,1]$. The reference peak depends on the fusion architecture, as discussed in Section~\ref{sec:fusion-models}.

%% file: sections/3_MLModels_and_Training.tex
We first describe the procedure for generating augmented training data, and then describe the two architectures used to evaluate the effectiveness of augmentation.

\subsection{Physically Motivated Data Augmentation}
\label{sec:data-augmentation}
\label{sec:perturbation-training}
We use the paths obtained for each UE location in the nominal digital twin to generate an ensemble of observations for that location. Rather than simulating the physical phenomena giving rise to variations in propagation (e.g., blockage by vehicles of different shapes and sizes, or variations in the electromagnetic properties of surfaces), we perturb their manifestations in the channel: the presence and strengths of individual paths and groups of paths. Our objective is not to reproduce the precise statistics of these phenomena, but to expose the positioning model to variations in multipath structure while retaining the information regarding location provided by the underlying geometry. We also vary the set of BSs providing observations. The same augmentation procedure is used for both fusion architectures.

\begin{figure}[t]
 \centering
 \includegraphics[width=\columnwidth]{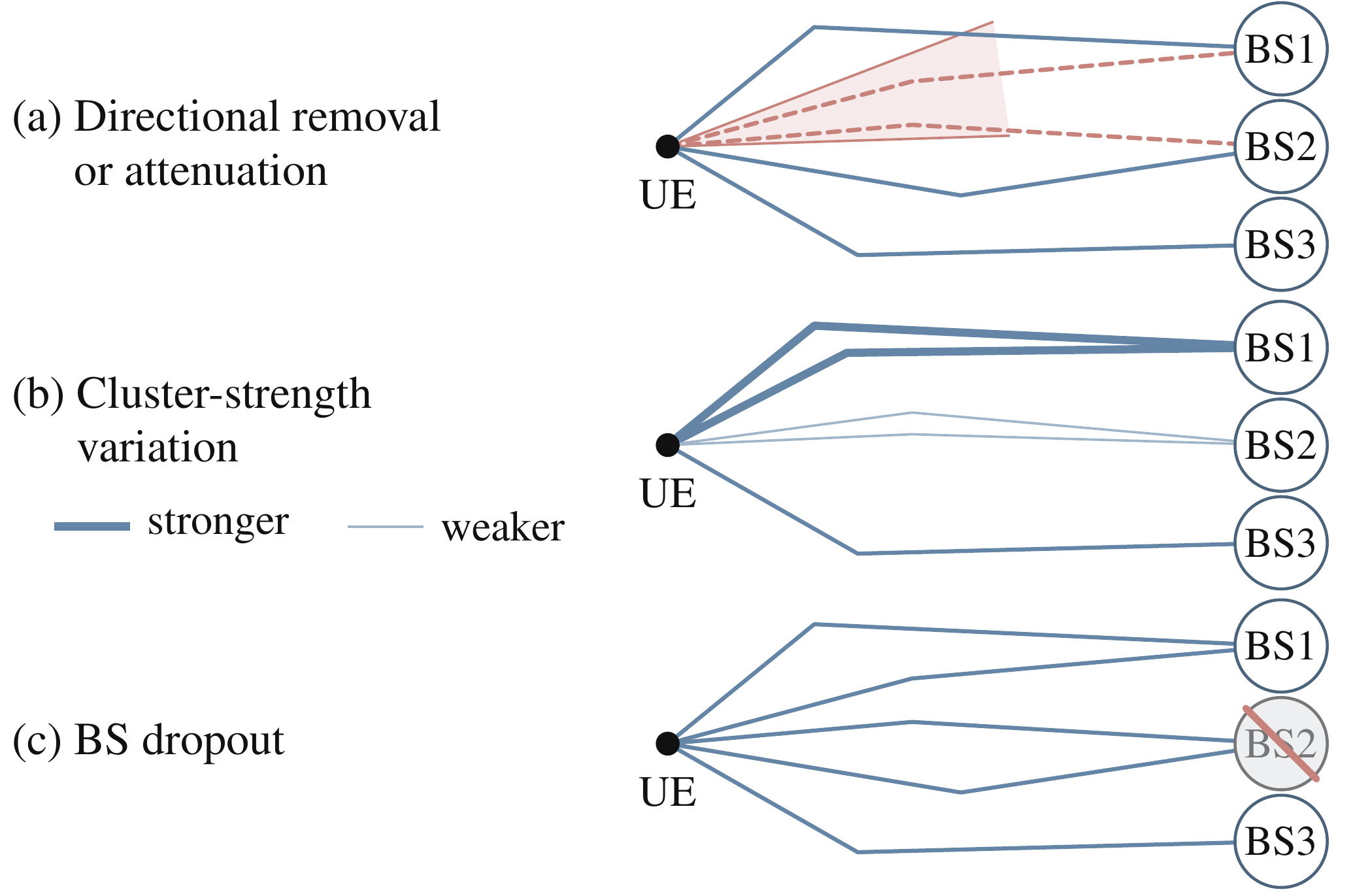}
 \caption{Data augmentation mechanisms.
 (a) A common UE-departure cone selects paths for removal or attenuation for all BSs.
 (b) Paths within each cluster share a gain, with independent gains across clusters.
 (c) BS dropout removes the input from a BS.
 Selected pairs of these operations are also used during training.}
 \label{fig:perturbation-mechanisms}
\end{figure}

The perturbations used for data augmentation are illustrated in Fig.~\ref{fig:perturbation-mechanisms}.
Directional removal and attenuation (Fig.~\ref{fig:perturbation-mechanisms}(a)) are motivated by obstructions near the UE that affect paths departing in similar directions, potentially toward several BSs.
For either operation, we select a path uniformly from all paths between the UE and the BSs and center a three-dimensional cone on its departure direction.
The cone half-angle is sampled uniformly from $\{5^\circ,10^\circ\}$.
Removal deletes the paths inside the cone, whereas attenuation reduces their amplitudes by a common amount sampled uniformly from $\{3,10,20\}$~dB.
Cluster-strength variation (Fig.~\ref{fig:perturbation-mechanisms}(b)) is motivated by uncertainty in relative path strengths, such as that associated with material mismatch.
For each BS, we group paths from the UE using their departure directions and propagation delays.
Starting with the earliest path, we collect the remaining paths within $10^\circ$ of its departure direction and 20~ns of its delay, repeating until all paths are grouped.
Each cluster receives an independent zero-mean Gaussian gain in dB, clipped to $\pm6$~dB.
A single standard deviation is sampled uniformly from $\{1,3\}$~dB for each augmented example and used for all BSs.
All paths within a cluster receive the same amplitude scaling, preserving their relative amplitudes and phases while varying the balance among clusters.
BS dropout (Fig.~\ref{fig:perturbation-mechanisms}(c)) models the unavailability of observations from one or more BSs, due, for example, to blockage or constraints on pilot reception at neighboring BSs.
We independently select each available BS input for removal with probability 0.2.
To retain at least one BS, we repeat the selection if all available inputs are selected for removal.
We also consider pairs of perturbations, choosing uniformly from five combinations: directional removal with either cluster-strength variation or BS dropout, directional attenuation with either cluster-strength variation or BS dropout, and cluster-strength variation with BS dropout.

We use the receiver processing in Section~\ref{sec:system} to generate beam--delay profiles from the modified paths.
For each training position, we retain the nominal example generated from the original digital-twin scene without added perturbations and precompute five augmented examples: one for each of the four individual perturbations and one using a sampled pair.
These examples are generated once and reused throughout training.
Each epoch includes one example per position, selected anew with probability 0.5 for the nominal example and 0.1 for each augmented example.

\subsection{Early and Late Fusion}
\label{sec:fusion-models}
We consider two options for processing the beam--delay profiles: (a)~early fusion, in which the profiles from the BSs are sent to a central processor which extracts features jointly, and (b)~late fusion, in which features are extracted independently at each BS and sent to a central processor for position estimation. For early fusion, the profiles are normalized relative to a common peak across BSs, whereas for late fusion we normalize each profile independently, so that its computation at a BS does not require information from the other BSs.

\begin{figure}[t]
 \centering
 \includegraphics[width=0.97\linewidth]{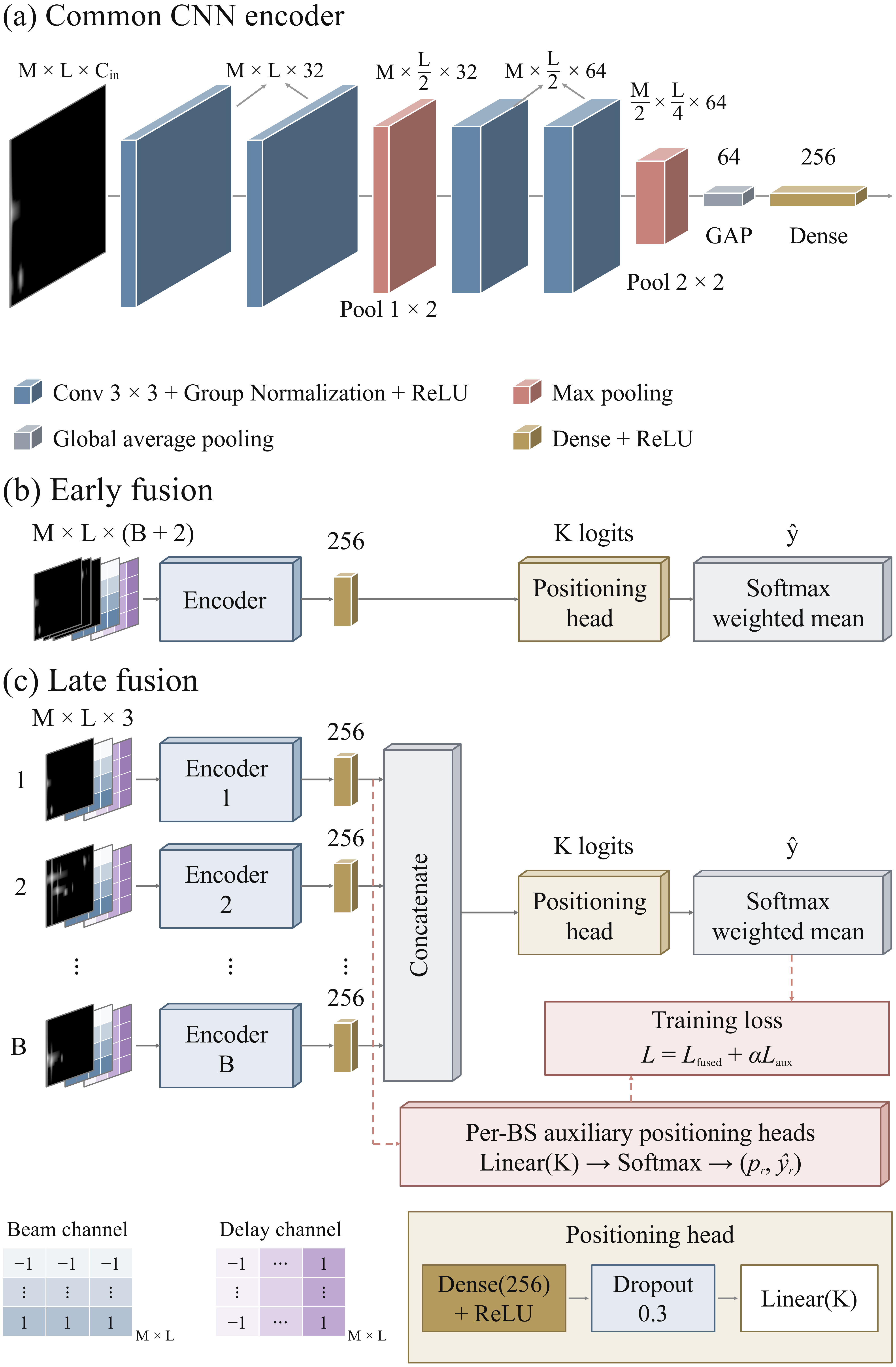}
 \caption{CNN encoder and fusion architectures.
 (a) Dimensions denote beam bins $\times$ delay bins $\times$ channels, followed by vector lengths.
 (b) Early fusion stacks $B$ profiles with a beam channel and a delay channel, giving $C_{\mathrm{in}}=B+2$.
 (c) Late fusion adds both channels to each BS profile ($C_{\mathrm{in}}=3$), then concatenates the independently learned feature vectors of dimension $d=256$.}
 \label{fig:fusion-overview}
\end{figure}

Both architectures employ the convolutional neural network (CNN) encoder shown in Fig.~\ref{fig:fusion-overview}(a). It consists of four $3\times3$ convolutional layers (32, 32, 64, and 64 filters, respectively), with unit stride and zero padding, followed in each case by group normalization (eight groups)~\cite{wu2018groupnorm} and ReLU activation. We employ max pooling ($1\times2$ after the second layer and $2\times2$ after the fourth, with strides equal to the window sizes), followed by global average pooling and a fully connected ReLU layer of dimension $d=256$.

While the use of convolutions allows us to extract common features across different portions of the beam--delay profiles, it is critical for positioning to also provide information regarding \emph{where} these features occur. To this end, following~\cite{liu2018coordconv}, we append two coordinate channels to the input, which vary linearly from $-1$ to $1$ along the beam and delay axes, respectively, and are constant along the other axis.

For early fusion (Fig.~\ref{fig:fusion-overview}(b)), the $B$ profiles are stacked together with the two coordinate channels and processed by a single encoder. For late fusion (Fig.~\ref{fig:fusion-overview}(c)), we employ BS-specific encoders (with independent weights), each taking as input one profile and the two coordinate channels. The $B$ feature vectors are concatenated prior to processing by the positioning head. In both architectures, the latter consists of a fully connected ReLU layer of dimension 256, followed by dropout (probability 0.3) and a linear output layer. Missing BS observations are represented by zero profiles for early fusion and zero feature vectors for late fusion (bypassing the corresponding encoders). The number of scalar values to be communicated per reporting BS is reduced from $ML$ for early fusion to $d$ for late fusion, a factor of 64 for the parameters considered here ($M=64$, $L=256$, $d=256$).

\subsection{Training Objectives}
\label{sec:training-objective}
We discretize the region of interest into a spatial grid and retain the $K$ cell centers $\{\mathbf c_k\}_{k=1}^{K}$ outside building footprints.
For a true position $\mathbf y\in\mathbb R^2$ in meters, the label $k^\star$ identifies its nearest eligible center.
Denoting $z_k$ the output logit for cell $k$, the cell probabilities and position estimate are
\begin{equation}
 p_k=\frac{\exp z_k}{\sum_{j=1}^{K}\exp z_j},\qquad
 \widehat{\mathbf y}=\sum_{k=1}^{K}p_k\mathbf c_k.
 \label{eq:position-head}
\end{equation}
The positioning loss combines mean-squared error (MSE) and cross-entropy (CE):
\begin{equation}
 \ell(\mathbf p,\mathbf y)
 =\underbrace{\tfrac12\|\widehat{\mathbf y}-\mathbf y\|_2^2}_{\mathrm{MSE}}
 +\beta\underbrace{\bigl(-\log p_{k^\star}\bigr)}_{\mathrm{CE}}.
 \label{eq:position-loss}
\end{equation}
MSE penalizes coordinate error, while CE encourages probability at the labeled cell, with $\beta$ controlling its contribution.
Early fusion minimizes this objective.

In late fusion, we add per-BS supervision to the positioning loss in~\eqref{eq:position-loss}, encouraging each encoder to learn features that are individually informative about position.
We attach a linear auxiliary positioning head to each BS feature vector before concatenation (Fig.~\ref{fig:fusion-overview}(c)).
Each auxiliary head uses the same grid, probability-to-position mapping, and loss.
Let $\mathbf p$ and $\mathbf p_r$ denote the probability vectors from the central positioning head and the auxiliary head of BS $r$, respectively.
For the set of available BSs $\mathcal B$, the total training loss is
\begin{equation}
 \mathcal L_{\mathrm{late}}=\underbrace{\ell(\mathbf p,\mathbf y)}_{\mathcal L_{\mathrm{fused}}}
 +\alpha\underbrace{\frac{1}{|\mathcal B|}\sum_{r\in\mathcal B}\ell(\mathbf p_r,\mathbf y)}_{\mathcal L_{\mathrm{aux}}}.
 \label{eq:auxiliary-loss}
\end{equation}
The auxiliary heads are used only during training, and the parameter $\alpha$ determines the relative emphasis on extracting features useful for positioning at each individual BS. Both architectures are trained using Adam.

%% file: sections/4_Experiments_and_Evaluation.tex
\subsection{Deployment and Evaluation Protocol}
\label{sec:experimental-configuration}
\begin{figure}[t]
 \centering
 \subfloat[Digital twin]{\begin{minipage}[c][1.65in][c]{0.49\columnwidth}
   \centering
   \includegraphics[width=\linewidth]{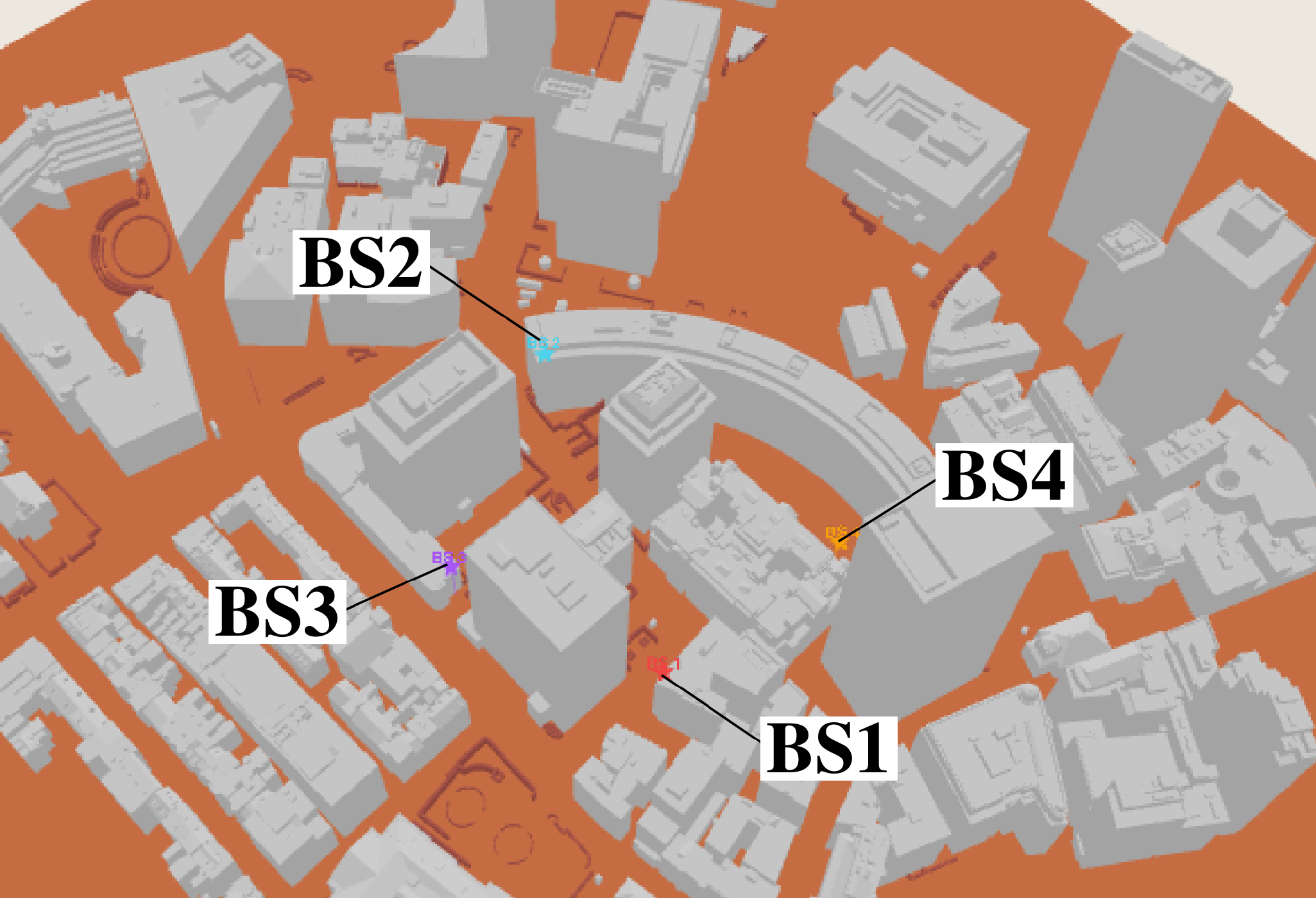}
  \end{minipage}}\hfill
 \subfloat[Outdoor grid]{\begin{minipage}[c][1.65in][c]{0.49\columnwidth}
   \centering
   \includegraphics[width=\linewidth,height=1.65in,keepaspectratio]{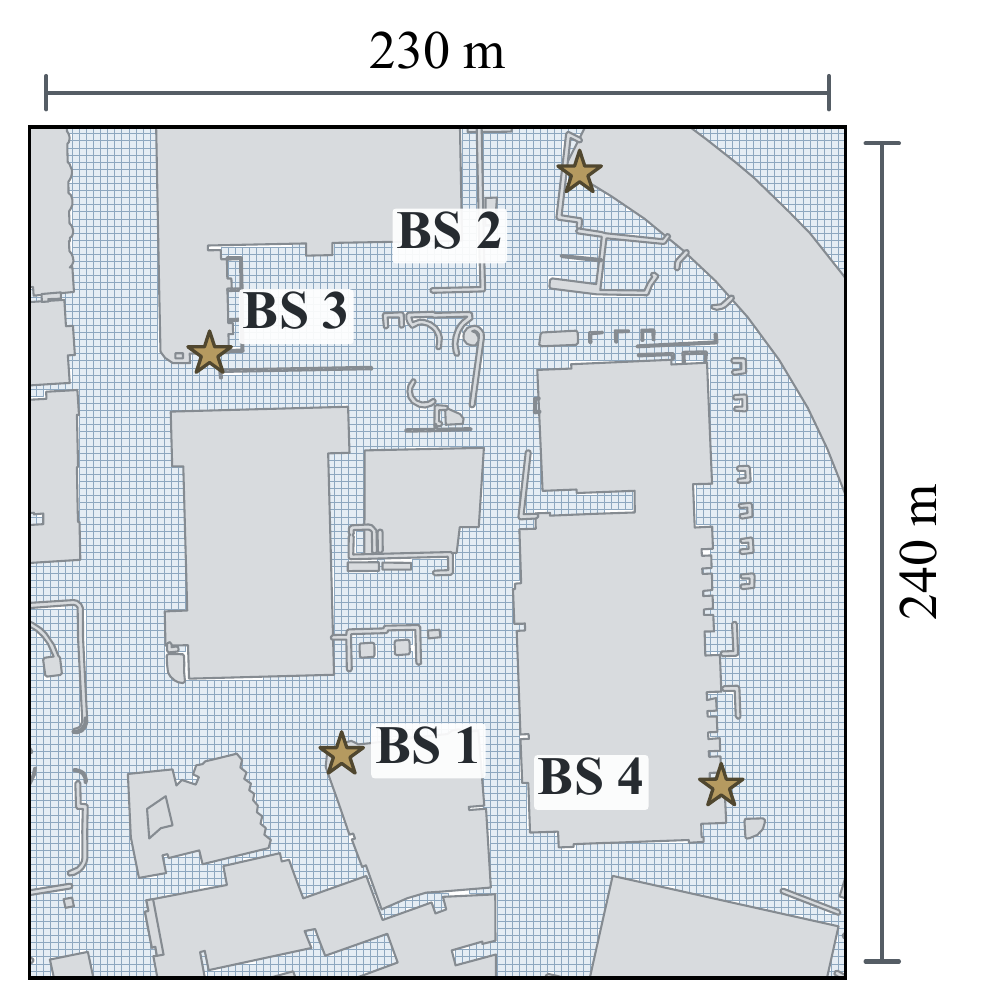}
  \end{minipage}}
 \caption{BostonTwin deployment with four BSs and the study region.
 In (b), gray denotes building footprints and blue the $2\times2$~m outdoor grid.}
 \label{fig:experimental-scene}
\end{figure}

The digital twin used in the experiments is constructed from BostonTwin~\cite{bostontwin} and covers a $230\times240$~m region near Cambridge Street and Somerset Street in downtown Boston, Massachusetts, as shown in Fig.~\ref{fig:experimental-scene}.
The modeled buildings reach approximately 156~m in height and are assigned brick or concrete radio materials.
The ground's relative permittivity and conductivity follow the medium dry ground model in ITU-R P.527-3~\cite{iturp5273}.
We use a 14~GHz center frequency and a 300~MHz bandwidth.
The transmit power is 30~dBm per UE, and the BS receiver noise figure is 5~dB.
Each of the four BSs uses a 64-element uniform linear array with element spacing $\lambda_c/2$, where $\lambda_c$ is the wavelength at the center frequency.
The BS1--BS4 antenna heights are 46, 56, 30, and 51~m, respectively.
The UE height is 1.5~m, with all heights referenced to the modeled ground plane.
Sionna RT generates paths accounting for line-of-sight propagation, specular reflection, refraction, and diffraction, and the receiver processing in Section~\ref{sec:system} converts these paths into profiles with $M=64$ beam bins and $L=256$ delay bins per BS.
For position prediction, the region is discretized into $2\times2$~m cells, retaining $K=7246$ outdoor cells after excluding building footprints.
The dataset contains 19201 user positions with at least one non-zero BS input, split into 13440 training, 1920 validation, and 3841 test positions.

We train with a batch size of 32, initial learning rate $3\times10^{-4}$ (halved after five epochs without improvement, with a minimum of $10^{-6}$), and a maximum of 200 epochs with early stopping after 25 epochs without improvement. Unless otherwise specified, the loss weights are $\beta=0.5$ and, for late fusion, $\alpha=0.3$. We report the mean and 90th percentile (P90) of the Euclidean positioning error, averaged over training seeds, along with sample standard deviations. These errors are computed for positions with at least one nonzero BS input; the number of excluded positions is also reported for each of the perturbation scenarios.

\begin{table}[t]
 \centering\footnotesize
 \setlength{\tabcolsep}{3pt}
 \caption{Nominal test positioning error (m) with the combined MSE--CE loss ($\beta=0.5$)}
 \label{tab:model-ablation}
 \begin{tabular}{@{}l>{\raggedright\arraybackslash}p{0.45\columnwidth}cc@{}}
  \toprule
  Fusion & Configuration & Mean & P90\\
  \midrule
  Early & With beam and delay channels & $11.67\pm2.03$ & $22.04\pm4.26$\\
   & Without beam and delay channels & $17.21\pm0.65$ & $37.86\pm3.82$\\
  \midrule
  Late & With beam and delay channels & $5.89\pm1.39$ & $12.18\pm2.66$\\
   & Without beam and delay channels & $8.86\pm0.72$ & $17.08\pm1.71$\\
   & With beam and delay channels, no auxiliary loss ($\alpha=0$) & $10.34\pm0.50$ & $23.83\pm1.60$\\
  \bottomrule
 \end{tabular}
\end{table}

\begin{table*}[t]
 \centering\footnotesize
 \setlength{\tabcolsep}{2pt}
 \caption{Mean and P90 positioning errors (m) with nominal and augmented training. Missing BS cases include propagation perturbations.}
 \label{tab:robustness}
 \begin{tabular*}{\textwidth}{@{\extracolsep{\fill}}l*{8}{r}r@{}}
  \toprule
   & \multicolumn{4}{c}{Early fusion} & \multicolumn{4}{c}{Late fusion} & Excluded\\
  \cmidrule(lr){2-5}\cmidrule(lr){6-9}
   & \multicolumn{2}{c}{Nominal training} & \multicolumn{2}{c}{Augmented training} & \multicolumn{2}{c}{Nominal training} & \multicolumn{2}{c}{Augmented training} & positions\\
  \cmidrule(lr){2-3}\cmidrule(lr){4-5}\cmidrule(lr){6-7}\cmidrule(lr){8-9}
  Condition & Mean & P90 & Mean & P90 & Mean & P90 & Mean & P90 & \\
  \midrule
  Nominal & $11.67\pm2.03$ & $22.04\pm4.26$ & $10.64\pm0.57$ & $20.61\pm1.58$ & $5.89\pm1.39$ & $12.18\pm2.66$ & $5.63\pm0.46$ & $12.09\pm1.09$ & 0\\
  Perturbed & $13.15\pm2.06$ & $25.52\pm4.51$ & $11.60\pm0.75$ & $23.10\pm1.87$ & $7.23\pm1.40$ & $14.77\pm2.98$ & $6.39\pm0.50$ & $13.53\pm0.89$ & 4\\
  No BS1 & $30.91\pm1.86$ & $105.44\pm7.57$ & $20.84\pm2.49$ & $55.02\pm9.31$ & $26.33\pm3.14$ & $92.16\pm19.00$ & $12.46\pm0.74$ & $31.94\pm3.60$ & 247\\
  No BS2 & $43.70\pm1.65$ & $163.94\pm6.57$ & $27.76\pm2.47$ & $84.36\pm12.91$ & $39.82\pm4.53$ & $130.16\pm29.67$ & $17.12\pm1.81$ & $38.11\pm4.02$ & 314\\
  No BS3 & $19.23\pm3.67$ & $49.40\pm13.66$ & $14.15\pm0.95$ & $29.96\pm2.12$ & $27.16\pm2.98$ & $79.82\pm11.26$ & $9.66\pm0.81$ & $20.75\pm1.68$ & 16\\
  No BS4 & $27.68\pm3.07$ & $74.41\pm5.56$ & $17.80\pm1.52$ & $39.34\pm4.10$ & $22.86\pm0.92$ & $67.49\pm0.69$ & $10.29\pm0.66$ & $22.76\pm1.73$ & 5\\
  \bottomrule
 \end{tabular*}
\end{table*}

\subsection{Nominal Performance}
\label{sec:ablations}
We first illustrate the roles of the beam and delay coordinate channels and the auxiliary losses in the absence of augmentation (Table~\ref{tab:model-ablation}). As expected, providing beam and delay channels significantly improves accuracy for both fusion architectures. For late fusion, encouraging the individual BS encoders to extract information regarding position by including the auxiliary losses in~\eqref{eq:auxiliary-loss} also yields a substantial improvement: the mean error is reduced from 10.34 to 5.89~m in this ablation. In a separate comparison, adding the CE term to the MSE loss provided modest gains, including a reduction in early-fusion P90 error from 24.43 to 22.04~m, with small tradeoffs in other metrics. We therefore use the combined loss for the experiments.

\subsection{Robustness to Propagation Changes and BS Availability}
We compare models trained with and without the augmentation described in Section~\ref{sec:data-augmentation}. We use the same 3841 test locations to evaluate each model for the nominal digital twin, for independently generated realizations of the propagation perturbations used in training, and for these perturbed inputs with observations from one of the four BSs removed. The results are summarized in Table~\ref{tab:robustness}.

Augmented training modestly reduces mean and P90 positioning errors for both architectures under nominal conditions and propagation perturbations alone. The gains are much larger when one BS input is also removed: for late fusion, the mean error decreases by approximately 53--64\%, with substantial reductions in P90 as well. Thus, we can employ a single augmented model to obtain positioning estimates for different sets of available BS observations, rather than training a separate model for each such set. For all four missing-BS scenarios, the best mean and P90 errors are obtained with augmented training and late fusion. We note that the comparison between early and late fusion is for the particular implementations considered here, which differ in normalization as well as in the manner in which the information from the BSs is combined.

The number of test locations at which all observations are unavailable depends strongly on which BS is removed. For example, on removing BS2, we have no nonzero BS input for 314 of the 3841 test locations (8.2\%). Thus, in addition to the positioning errors at locations for which we can make estimates, coverage with respect to positioning is of interest in designing a deployment.

%% file: sections/5_Discussion.tex
The increasing availability of geographic data and efficient ray tracing tools makes the fidelity required of a digital twin, rather than the site specificity of the learned model per se, a key issue in assessing scalability. It is of particular interest to determine whether relatively coarse geometric models, together with appropriate augmentation, suffice for zero-shot or nearly zero-shot transfer (i.e., with no or few site-specific labeled channel measurements). The choice of signal representation is important in this context: at the carrier frequencies of interest for large bandwidths, errors in geometry of the order of centimeters can significantly change the phases of the propagation paths, but may have a much smaller impact on their angles and relative delays. Even magnitude profiles, however, can be affected by interference between unresolved paths. Another issue is the extent to which a small set of path-level perturbations can provide robustness to a wide range of physical phenomena, avoiding the cost of explicitly modeling and ray tracing each variant of the environment. The interplay between twin fidelity, signal representation, and augmentation merits systematic investigation.

In a cellular deployment, the BSs providing useful observations for a UE may vary with location, blockage, and the resources available for pilot reception at neighboring BSs. Late fusion is attractive in this setting because feature extraction can be performed independently at each BS, with a relatively small amount of information communicated to the fusion center. Rather than restricting ourselves to a fixed set of BSs, as in the present study, it would be of interest to investigate architectures that can accommodate varying sets of cooperating BSs, including as the UE moves between cells. Other practical issues include the acquisition of local timing references in the presence of noise and the availability of sufficiently wideband array observations at the BSs.

The numerical results reported here are for a single simulated deployment, with test perturbations drawn from the same classes as those employed in training; they do not establish transfer to the physical world. Evaluation using independently modified physical scenes in simulation, and ultimately measured channels, is required to establish whether zero-shot transfer is feasible, or how much site-specific calibration is needed. It is also of interest to characterize performance specifically for users in NLOS to all available BSs, and to develop estimates of confidence in the reported position.

%% file: sections/Acknowledgments.tex
This work was supported in part by the Center for Ubiquitous Connectivity (CUbiC), sponsored by Semiconductor Research Corporation (SRC) and Defense Advanced Research Projects Agency (DARPA) under the JUMP 2.0 program,
and in part by the National Science Foundation under grant CNS-2148303 through the RINGS program and Award 2554552 through the VINES Track 2 AReS project.
The authors acknowledge computing support from
\mbox{Bridges-2}~\cite{brown2021bridges2} (NSF OAC-1928147) at the
Pittsburgh Supercomputing Center (PSC) through
National Artificial Intelligence Research Resource (NAIRR) Pilot
allocation NAIRR240074, and NCSA Delta (NSF OAC-2005572) through Advanced
Cyberinfrastructure Coordination Ecosystem: Services \& Support
(\mbox{ACCESS})~\cite{boerner2023access} allocation ELE260046.
ACCESS is supported by NSF grants 2138259, 2138286, 2138307,
2137603, and 2138296.

%% file: references.bib
@IEEEtranBSTCTL{IEEEcontrol,
  CTLuse_forced_etal = {yes},
  CTLmax_names_forced_etal = {6},
  CTLnames_show_etal = {1}
}

@inproceedings{liu2018coordconv,
  author       = {Liu, Rosanne and Lehman, Joel and Molino, Piero and Petroski Such, Felipe and Frank, Eric and Sergeev, Alex and Yosinski, Jason},
  title        = {An Intriguing Failing of Convolutional Neural Networks and the {CoordConv} Solution},
  booktitle    = {Adv. Neural Inf. Process. Syst.},
  year         = {2018},
  volume       = {31},
  pages        = {9605--9616}
}

@inproceedings{morais2024digitaltwin,
  author       = {Morais, Jo{\~a}o and Alkhateeb, Ahmed},
  title        = {Localization in Digital Twin {MIMO} Networks: A Case for Massive Fingerprinting},
  booktitle    = {Proc. IEEE ICC Workshops},
  year         = {2024},
  pages        = {276--281},
  doi          = {10.1109/ICCWorkshops59551.2024.10615652}
}

@inproceedings{vieira2017fingerprinting,
  author       = {Vieira, Joao and Leitinger, Erik and Sarajlic, Muris and Li, Xuhong and Tufvesson, Fredrik},
  title        = {Deep Convolutional Neural Networks for Massive {MIMO} Fingerprint-Based Positioning},
  booktitle    = {Proc. IEEE PIMRC},
  year         = {2017},
  pages        = {1--6},
  doi          = {10.1109/PIMRC.2017.8292280}
}

@article{wu2021localize,
  author       = {Wu, Chi and Yi, Xinping and Wang, Wenjin and You, Li and Huang, Qing and Gao, Xiqi and Liu, Qing},
  title        = {Learning to Localize: A {3D CNN} Approach to User Positioning in Massive {MIMO-OFDM} Systems},
  journal      = {IEEE Trans. Wireless Commun.},
  year         = {2021},
  volume       = {20},
  number       = {7},
  pages        = {4556--4570},
  doi          = {10.1109/TWC.2021.3060482},
  month        = jul
}

@inproceedings{gante2018beamformed,
  author       = {Gante, Jo{\~a}o and Falc{\~a}o, Gabriel and Sousa, Leonel},
  title        = {Beamformed Fingerprint Learning for Accurate Millimeter Wave Positioning},
  year         = {2018},
  booktitle    = {Proc. IEEE VTC-Fall},
  pages        = {1--5},
  doi          = {10.1109/VTCFall.2018.8690987}
}

@inproceedings{schuhmacher2026robust,
  author       = {Schuhmacher, Luisa and Sallouha, Hazem and Gryech, Ihsane and Pollin, Sofie},
  title        = {Data Augmentation and Attention for massive {MIMO}-based Indoor Localization in Changing Environments},
  booktitle    = {Proc. IEEE ICC},
  year         = {2026},
  pages        = {1--6},
  doi          = {10.1109/ICC59461.2026.11588126}
}

@article{serbetci2025augmentation,
  author       = {Serbetci, Omer Gokalp and Burghal, Daoud and Molisch, Andreas F.},
  title        = {Wireless Channel Aware Data Augmentation Methods for Deep Learning-Based Indoor Localization},
  journal      = {IEEE Trans. Wireless Commun.},
  year         = {2025},
  volume       = {24},
  number       = {12},
  pages        = {9811--9825},
  doi          = {10.1109/TWC.2025.3575425},
  month        = dec
}

@inproceedings{bostontwin,
  author       = {Testolina, Paolo and Polese, Michele and Johari, Pedram and Melodia, Tommaso},
  title        = {{Boston Twin}: the {Boston} Digital Twin for Ray-Tracing in {6G} Networks},
  booktitle    = {Proc. ACM Multimedia Syst. Conf. (MMSys)},
  year         = {2024},
  pages        = {441--447},
  doi          = {10.1145/3625468.3652190}
}

@inproceedings{hoydis2023sionna,
  title        = {{Sionna RT}: Differentiable Ray Tracing for Radio Propagation Modeling},
  author       = {Hoydis, Jakob and A{\"\i}t Aoudia, Fay{\c{c}}al and Cammerer, Sebastian and Nimier-David, Merlin and Binder, Nikolaus and Marcus, Guillermo and Keller, Alexander},
  booktitle    = {Proc. IEEE GLOBECOM Workshops},
  pages        = {317--321},
  year         = {2023},
  doi          = {10.1109/GCWkshps58843.2023.10465179}
}

@inproceedings{wu2018groupnorm,
  author       = {Wu, Yuxin and He, Kaiming},
  title        = {Group Normalization},
  booktitle    = {Proc. Eur. Conf. Comput. Vis. (ECCV)},
  year         = {2018},
  pages        = {3--19},
  doi          = {10.1007/978-3-030-01261-8_1}
}

@article{bai2020urbanGNSS,
  author       = {Bai, Xiwei and Wen, Weisong and Hsu, Li-Ta},
  title        = {Using Sky-pointing fish-eye camera and {LiDAR} to aid {GNSS} single-point positioning in urban canyons},
  journal      = {IET Intell. Transp. Syst.},
  year         = {2020},
  volume       = {14},
  number       = {8},
  pages        = {908--914},
  doi          = {10.1049/iet-its.2019.0587},
  month        = aug
}

@inproceedings{li2024geo2sigmap,
  author       = {Li, Yiming and Li, Zeyu and Gao, Zhihui and Chen, Tingjun},
  title        = {{Geo2SigMap}: High-Fidelity {RF} Signal Mapping Using Geographic Databases},
  booktitle    = {Proc. IEEE DySPAN},
  year         = {2024},
  pages        = {277--285},
  doi          = {10.1109/DYSPAN60163.2024.10632773}
}

@misc{overturebuildings,
  author       = {{Overture Maps Foundation}},
  title        = {Buildings Guide},
  note         = {{Accessed}: Nov. 25, 2026},
  url          = {https://docs.overturemaps.org/guides/buildings/}
}

@article{zhang2019gnsserrormap,
  author       = {Zhang, Guohao and Hsu, Li-Ta},
  title        = {A New Path Planning Algorithm Using a {GNSS} Localization Error Map for {UAVs} in an Urban Area},
  journal      = {J. Intell. Robot. Syst.},
  year         = {2019},
  volume       = {94},
  pages        = {219--235},
  doi          = {10.1007/s10846-018-0894-5},
  month        = apr,
  number       = {1}
}

@standard{3gpp38305,
  title        = {{5G}; {NG} Radio Access Network ({NG-RAN}); Stage 2 Functional Specification of User Equipment ({UE}) Positioning in {NG-RAN}},
  organization = {ETSI},
  type         = {TS},
  number       = {138~305 V19.1.0},
  year         = {2026},
  month        = feb
}

@techreport{ericsson2026positioning,
  author       = {Sugirtharaj, David and Sandberg, Sara and Fodor, G{\'a}bor and Gunnarsson, Fredrik and Ara{\'u}jo, Jos{\'e}},
  title        = {{5G} Positioning: Locating {5G} Devices Anywhere},
  institution  = {Ericsson},
  type         = {White Paper},
  year         = {2026},
  month        = jan,
  url          = {https://www.ericsson.com/en/reports-and-papers/white-papers/5g-positioning},
  number       = {BNEW-26:001411 Uen}
}

@standard{iturp5273,
  title        = {Electrical Characteristics of the Surface of the {Earth}},
  organization = {ITU-R},
  type         = {Rec.},
  number       = {\mbox{P.527-3}},
  year         = {1992},
  month        = mar
}

@article{ying2026nyuray,
  author       = {Ying, Mingjun and Shakya, Dipankar and Ma, Peijie and Qian, Guanyue and Rappaport, Theodore S.},
  title        = {Site-Specific Location Calibration and Validation of Ray-Tracing Simulator {NYURay} at Upper Mid-Band Frequencies},
  journal      = {npj Wireless Technol.},
  year         = {2026},
  volume       = {2},
  month        = mar,
  note         = {{Art. no. 8}},
  doi          = {10.1038/s44459-025-00014-x}
}

@article{gonultas2022fusion,
  author       = {G{\"o}n{\"u}lta{\c{s}}, Emre and Lei, Eric and Langerman, Jack and Huang, Howard and Studer, Christoph},
  title        = {{CSI}-Based Multi-Antenna and Multi-Point Indoor Positioning Using Probability Fusion},
  journal      = {IEEE Trans. Wireless Commun.},
  volume       = {21},
  number       = {4},
  pages        = {2162--2176},
  year         = {2022},
  doi          = {10.1109/TWC.2021.3109789},
  month        = apr
}

@misc{osm3dbuildings,
  author       = {{OpenStreetMap contributors}},
  title        = {Simple {3D} Buildings},
  note         = {{Accessed}: Nov. 29, 2026},
  url          = {https://wiki.openstreetmap.org/wiki/Simple_3D_buildings}
}

@inproceedings{tobin2017randomization,
  author       = {Tobin, Josh and Fong, Rachel and Ray, Alex and Schneider, Jonas and Zaremba, Wojciech and Abbeel, Pieter},
  title        = {Domain Randomization for Transferring Deep Neural Networks from Simulation to the Real World},
  booktitle    = {Proc. IEEE/RSJ IROS},
  year         = {2017},
  pages        = {23--30},
  doi          = {10.1109/IROS.2017.8202133}
}

@inproceedings{peng2018randomization,
  author       = {Peng, Xue Bin and Andrychowicz, Marcin and Zaremba, Wojciech and Abbeel, Pieter},
  title        = {Sim-to-Real Transfer of Robotic Control with Dynamics Randomization},
  booktitle    = {Proc. IEEE ICRA},
  year         = {2018},
  pages        = {3803--3810},
  doi          = {10.1109/ICRA.2018.8460528}
}

@inproceedings{jiang2023beamprediction,
  author       = {Jiang, Shuaifeng and Alkhateeb, Ahmed},
  title        = {Digital Twin Based Beam Prediction: Can We Train in the Digital World and Deploy in Reality?},
  booktitle    = {Proc. IEEE ICC Workshops},
  year         = {2023},
  pages        = {36--41},
  doi          = {10.1109/ICCWorkshops57953.2023.10283592}
}

@inproceedings{boerner2023access,
 author = {Boerner, Timothy J. and Deems, Stephen and Furlani, Thomas R. and Knuth, Shelley L. and Towns, John},
 title = {{\mbox{ACCESS}}: Advancing Innovation: {NSF}'s Advanced Cyberinfrastructure Coordination Ecosystem: Services \& Support},
 booktitle = {Proc. Pract. Exp. Adv. Res. Comput. (PEARC)},
 year = {2023},
 pages = {173--176},
 doi = {10.1145/3569951.3597559}
}

@inproceedings{brown2021bridges2,
 author = {Brown, Shawn T. and Buitrago, Paola and Hanna, Edward and Sanielevici, Sergiu and Scibek, Robin and Nystrom, Nicholas A.},
 title = {{Bridges-2}: A Platform for Rapidly-Evolving and Data Intensive Research},
 booktitle = {Proc. Pract. Exp. Adv. Res. Comput. (PEARC)},
 year = {2021},
 pages = {1--4},
 doi = {10.1145/3437359.3465593}
}
